\documentclass[preprint,12pt,authoryear]{elsarticle}
\usepackage{setspace}
\usepackage{lineno}
\usepackage[a4paper,margin=2.5cm]{geometry}
\usepackage[T1]{fontenc}
\usepackage[utf8]{inputenc}
\usepackage{amsmath,amssymb,amsthm}
\usepackage{booktabs}
\usepackage{tabularx}
\usepackage{array}
\usepackage{graphicx}
\usepackage{enumitem}
\usepackage[hidelinks]{hyperref}
\newcolumntype{C}{>{\centering\arraybackslash}X}
\newtheorem{proposition}{Proposition}
\newtheorem{corollary}{Corollary}
\theoremstyle{definition}
\newtheorem{assumption}{Assumption}
\newtheorem{definition}{Definition}

\newcommand{\DD}{\mathrm{DD}}
\newcommand{\VR}{\mathrm{VR}}

\journal{European Journal of Operational Research}

\begin{document}

\begin{frontmatter}

\title{Distance to Drift for Financial Boundary Monitoring}

\author[a]{Abdullah Karasan\corref{cor1}}
\ead{akarasan@umbc.edu}
\author[b]{Gerhard-Wilhelm Weber}
\cortext[cor1]{Corresponding author.}
\affiliation[a]{organization={University of Maryland, Baltimore County},
  city={Baltimore}, state={MD}, country={USA}}
\affiliation[b]{organization={Faculty of Engineering Management, Poznan University of Technology},
  city={Poznan}, country={Poland}}

\begin{abstract}
Effective financial monitoring should not only identify when a boundary is crossed, but also assess how close a series is to that boundary and how likely it is to reach it. To address this problem, we introduce the \emph{Distance to Drift}, which connects the volatility-scaled distance of a series from its review boundary with crossing probabilities, the time to crossing and monitoring priorities. The approach combines a Brownian benchmark that provides analytical first-passage approximations with an adaptive boundary calibration procedure that uses rolling quantiles of past largest departures to control crossing frequencies. Using 150 financial series, including stock prices, exchange rates, cryptocurrencies and market indicators, we show that the adaptively calibrated boundaries are crossed between 0.85 and 1.19 times as often as targeted, whereas boundaries based on the normal distribution are crossed up to three times as often. Further, we investigate whether the analytical crossing probabilities carry information beyond the observed crossing rate. In all sixteen sample--horizon combinations, they outperform a constant forecast equal to that rate. In several samples, a monotone recalibration based on past crossings further improves the level of the probabilities. The Distance to Drift also ranks series by crossing risk better than their relative proximity to the boundary in all sixteen comparisons. Overall, the study provides a single framework to calibrate review boundaries, forecast crossing probabilities and times, and prioritise series for review before a boundary is reached.
\end{abstract}


\end{frontmatter}

\section{Introduction}\label{sec:intro}

Data drift monitoring aims to anticipate when a financial series will move beyond a pre-specified boundary. Indeed, if a series is approaching such a boundary and there is scope for further movement, early monitoring becomes appropriate. However, the interpretation of the distance to a boundary varies between series and across different market situations. For example, for a stable currency a particular distance to a boundary may indicate a highly unlikely occurrence, whereas for a more volatile financial asset the same distance may indicate something requiring immediate action. Hence, a data drift monitoring system should convert distance to a boundary into estimates of both the probability of crossing it and the time until a series crosses it.

Data drift monitoring is particularly important in financial applications, where data distributions can change over time and affect the reliability of analytical models. Changes in market conditions, asset behaviour, and economic relationships can alter the statistical properties of financial data. In practice, financial institutions monitor multiple data streams to detect such changes and determine when further investigation or model reassessment is necessary. As the number of monitored series increases, identifying which series are approaching a drift boundary and estimating when a boundary crossing may occur become important operational challenges. Deciding which series to review, and when, is therefore a problem of allocating limited monitoring resources under uncertainty, a long-standing concern of operational research.

Existing monitoring approaches address different aspects of this problem but do not provide a unified assessment of drift proximity, crossing probability, and timing. A fixed threshold reports a crossing only once it has happened. The distance to the threshold shows how close a series is, but it does not allow a calm and a volatile series to be compared. Dividing this distance by volatility makes series comparable, but the result is still not a probability and says nothing about timing. Value at Risk attaches a probability to a loss, but it refers to the end of a horizon, whereas a review is triggered on the first date on which the boundary is exceeded. First-passage models of remaining useful life in reliability forecast when a single degrading unit reaches a failure level, but they take that level as given and do not rank many units against each other.

To address these limitations, we develop \emph{Distance to Drift} that expresses the distance to a predefined drift boundary in terms of forecast volatility and translates this normalised distance into crossing probabilities and forecasts. The approach revisits the distance-to-default concept in structural credit risk, where the distance to a default threshold is scaled by the volatility of the underlying asset value. In this study, each monitoring cycle is defined by a reference level and a drift boundary. The boundary is fixed within each cycle, and updated volatility determines the estimated probability and timing of reaching it. This distinction keeps the monitoring criterion fixed while allowing the estimated crossing risk to evolve as new data become available. The geometry is that of a double-barrier option. The series plays the role of the underlying price, the two boundaries are the barriers, and a crossing corresponds to a knock-out \citep{BroadieGlassermanKou1997}.

Given the monitoring objective, this study considers two approaches to boundary construction. In the first, the boundary is specified externally to represent a predefined tolerance for changes in a financial indicator. The boundary remains fixed, and the framework estimates the probability of crossing it under the prevailing volatility conditions. In the second, the boundary is determined by a target crossing frequency, with its width adjusted using historical observations to achieve the desired frequency of monitoring events. Our empirical analysis focuses on this adaptive construction and evaluates both its ability to control crossing frequencies and the accuracy of the forecasts generated within successive monitoring cycles.

In this regard, this study makes three contributions. Firstly, \emph{Distance to Drift} extends the distance-to-default approach used in credit risk analysis to monitor any financial series against a pre-defined review boundary. From this single measure, monitoring systems can obtain crossing probabilities, the time to crossing and an ordering of series. Secondly, rather than using a static normal multiplier to define monitoring boundaries, the \emph{feedback boundary} is set from historical realised movements to achieve a targeted crossing rate. Finally, we analyse separately the effectiveness of the monitoring boundaries and of the associated probability and time-to-crossing forecasts, enabling us to identify where each element performs well.

The empirical evaluation includes 87 equities, 18 foreign exchange rates, 37 crypto assets and eight market indicators. Using feedback boundaries substantially improves agreement between realised and target crossing rates compared to boundaries based on the normal distribution. Analytical probability forecasts show positive Brier skill, that is, improved accuracy relative to a constant forecast, for all sixteen sample--horizon combinations. Further improvements in average probability calibration are achieved for several groups of series using an isotonic function fitted to historical data to recalibrate the probability forecasts. Distance to Drift ranks series better than relative proximity to the boundary in terms of the area under the receiver operating characteristic (ROC) curve in all sixteen comparisons, and the difference is statistically significant in four. Together, these findings distinguish the information supplied by a monitoring score from the reliability of the probabilities and horizons attached to it.

The paper is organised as follows. Section~\ref{sec:related} relates the framework to the literature. Section~\ref{sec:theory} develops the theory, from the definition of the measure to the rule that sets the boundary. Section~\ref{sec:emp} presents the data, the design and the results. Section~\ref{sec:conc} concludes.

\section{Related literature}\label{sec:related}

Structural models assess an entity's probability of default based on information relating to its assets and debts. Default is triggered when assets fall to a particular threshold associated with a firm's debts. \citet{Merton1974} defines default as occurring at some pre-determined point in time when assets are below such a threshold, whereas \citet{BlackCox1976} allow default at any time before that point when assets hit such a threshold. \citet{CrosbieBohn2003} provide a further refinement by normalising the difference between assets and the default threshold by asset volatility. This provides a useful measure which can then be used to analyse patterns in defaults. \citet{BharathShumway2008} assess whether this more elaborate measure provides additional information regarding default prediction beyond that provided by a more basic measure. This study extends this analysis by using the distance-to-volatility ratio to assess how far a series has drifted from an initial point.

Statistical monitoring has long used accumulated information to identify conditions requiring attention. For example, geometrically weighted charts weight more recent data but also take into account previous data \citep{Roberts1959}. Monitoring schemes alert us when a monitoring statistic crosses a pre-defined control line. In contrast, first-passage approaches quantify the probability and time at which such crossings will occur. The Brownian based methods utilise existing first-passage solutions and the correction for sampling at specific times follows work on the so-called barrier options \citep{KaratzasShreve1991,BroadieGlassermanKou1997}. As a result, the monitoring scheme can be understood in terms of an event that takes into account all data values rather than just data at one point in time to determine whether action is required.

First-passage models of a Wiener process are also central to reliability and maintenance in operational research. There, the remaining useful life of an asset is the time until its degradation path first reaches a failure threshold, and its distribution is derived from the same first-passage results \citep{SiEtAl2011,ZhangEtAl2018}. These models answer for one degrading unit the question that this paper answers for many monitored series. The main difference lies in the boundary, which in maintenance is a physical failure level and here is a review threshold chosen to meet a target frequency.

A first-passage forecast requires a review boundary and a model of how the financial series can move before the forecast horizon. In this study, a crossing flags a large departure from the cycle's starting value for review. Such departures can occur even when the dynamics of the series are stable, so volatility helps determine how likely a crossing is from the current position. Bollerslev's GARCH model enables conditional variances to react to both past squared shocks and past conditional variances \citep{Bollerslev1986}. \citet{HansenLunde2005} show that a GARCH(1,1) provides a strong model for exchange rates and that more elaborate models enhance predictions of volatilities for IBM returns. \citet{BaroneAdesiEtAl1999} create sample paths by re-sampling standardised past shocks and updating volatilities along each path. Once a level has been defined, the fraction of sample paths which cross this level at particular times provides an estimate of the probability of crossing. The Brownian benchmark in this paper approximates the same probability analytically using the distances to both boundaries, current volatility, and the forecast horizon.

Given the target crossing frequency is specified, we are able to calculate how wide the boundary must be for that to happen. Selecting a boundary in this way is a quantile calculation similar to Value-at-Risk (VaR) that is applied to the largest movement within the horizon. \citet{KritzmanRich2002} study the probability of reaching a loss threshold at any point during a horizon. \citet{BoudoukhEtAl2004} use the lowest cumulative return reached during the horizon to construct MaxVaR, and \citet{BakshiPanayotov2010} use first-passage probabilities to study how jumps affect within-horizon risk.

Setting a boundary from an empirical quantile of historical data is the idea behind conformal prediction, which shows that such a quantile is exceeded with the intended frequency when past and new observations are interchangeable \citep{VovkGammermanShafer2005}.

Christoffersen's distinction between unconditional and conditional coverage paves the way for examining both average crossing frequencies and the performance of forecasts \citep{Christoffersen1998}. Scoring rules assess the quality of probabilistic predictions \citep{GneitingRaftery2007}. The area under a ROC curve (AUC) quantifies how well a score orders those observations which cross the boundary within the forecast horizon, relative to those which remain inside the boundary throughout \citep{HanleyMcNeil1982}. In operational research, the AUC is a standard criterion for benchmarking credit scoring models \citep{LessmannEtAl2015}, and it has also been used as the objective when constructing credit rating classes \citep{KurumYildirakWeber2012}.

\section{Theory}\label{sec:theory}

The monitoring of data drift consists of two stages. At the start of each cycle historical data is used to define a boundary around the series' initial value. New data is then used within each cycle to assess both the probability that during that cycle the series will cross this boundary and when this may happen. Separating these two processes enables the boundary to be adjusted to reflect changes in the market over successive cycles. Forecasts are made based on the cycle-specific boundary. First we define the relationships used for making forecasts. We then explain how cycle boundaries are set. Throughout, a boundary is called calibrated when it is crossed as often as the specified probability implies, and a forecast is called calibrated when events predicted to occur with probability $p$ happen in a proportion $p$ of instances.

As explained below, two different time domains are used. The basic model operates in continuous time since the reflection principle applies to Brownian motion. Data is, however, only recorded discretely in time, so crossings which occur between successive data collection times are not detected. Subsection~\ref{sec:within} adjusts the continuous-time expression to account for this.

\subsection{Monitoring cycles and adaptive boundaries}

Let $X_t$ be the logarithm of the observed value for prices and exchange rates, and the observed level for rates, spreads and other indicators. For a cycle beginning at date $c$, with initial value $X_c$, the change from the initial value is
\[
Y_{c,t}=X_t-X_c,\qquad t\ge c.
\]
For a price $P_t$, this gives $Y_{c,t}=\log(P_t/P_c)$. Let $\mathcal F_t$ be the information available at date $t$. The boundary $L_c$ is determined by $\mathcal F_c$. As $L_c$ is a dynamic boundary, its value depends on the history up to date $c$ but remains the same within the cycle beginning at $c$. The cycle continues until its first boundary crossing or the end of the observation period. The remaining time to a crossing is
\[
\tau_{c,t}=\min\{j\in\{1,2,\ldots\}:|X_{t+j}-X_c|>L_c\}.
\]
This is the number of observation periods from date $t$ until the series first crosses its boundary. For daily data it is a number of days. If no crossing happens during the observation period, we set $\tau_{c,t}=\infty$.

Thus, a \emph{monitoring cycle} can be defined as one monitoring run for a series from date $c$ to the first boundary crossing or the end of the observation period. Figure~\ref{fig:example} shows one such cycle. From now on, we consider a single cycle, drop its index and use $Y_t$ and $\tau_t$ instead of $Y_{c,t}$ and $\tau_{c,t}$. A forecast is made while the series is still inside its boundary, that is, while $|Y_t|<L_c$.

Both the boundary and the forecasts depend on volatility estimated from past observations. In this study, two volatility estimates are needed, the first when a boundary is set and the second each time a forecast is made. The volatility estimate at the cycle's start, $\widehat\sigma_{E,c}$, determines the scale of $L_c$, and the current estimate, $\widehat\sigma_t$, updates crossing forecasts as observations arrive. Updating $\widehat\sigma_t$ changes the forecast for the existing boundary, whereas recalibrating $L_c$ sets the event for a new cycle. Subsection~\ref{sec:limit} specifies this boundary rule.

\begin{assumption}\label{ass:rw}
Conditional on $\mathcal F_c$, future changes satisfy $X_{c+s}-X_c=\sigma W_s$, where $W$ is standard Brownian motion independent of $\mathcal F_c$ and $\sigma>0$ is known and constant. The series is observed at integer dates.
\end{assumption}

Although $L_c$ depends on the past observations, its value is known when conditioning on $\mathcal F_c$. Under Assumption~\ref{ass:rw}, for $t\ge c$,
\begin{equation}\label{eq:rw}
Y_{t+h}-Y_t=\sigma\sqrt h\,\varepsilon,
\qquad \varepsilon\sim\mathcal N(0,1),
\end{equation}
where $\varepsilon$ is independent of $\mathcal F_t$. This benchmark links the scale of future changes to the monitoring horizon. In applications, substituting $\widehat\sigma_t$ for $\sigma$ produces an updating forecasting rule whose accuracy is evaluated empirically.

\subsection{The Distance to Drift}

\begin{definition}\label{def:dd}
For a cycle with boundary $L_c$, define the distances to its upper and lower boundaries as
\begin{equation}\label{eq:dpm}
D_t^+(h)=\frac{L_c-Y_t}{\sigma\sqrt h},\qquad
D_t^-(h)=\frac{L_c+Y_t}{\sigma\sqrt h}.
\end{equation}
The \emph{Distance to Drift} is the distance to the nearer boundary,
\begin{equation}\label{eq:dd}
\DD_t(h)=\min\{D_t^+(h),D_t^-(h)\}
=\frac{L_c-|Y_t|}{\sigma\sqrt h}.
\end{equation}
\end{definition}

The numerator is the movement still required to reach the nearer boundary and does not depend on the horizon. The horizon $h$ enters only through the denominator, $\sigma\sqrt h$, which is the typical size of a change over $h$ periods. A small value can therefore arise because the series has moved towards its boundary, because volatility has increased, or because the horizon is longer. In the empirical measure, $\widehat\DD_t(h)$, current volatility $\widehat\sigma_t$ replaces $\sigma$, while the cycle's initial value and $L_c$ remain unchanged. Both signed distances are retained when calculating the probability of crossing either boundary.

\subsection{Probability of exceeding the boundary at a horizon}

The distance becomes a probability once the distribution of future changes is specified. We begin with the simplest question that can be asked about the boundary, namely whether the series will lie outside it at a given future date $t+h$. The answer depends on that date alone and not on the path between $t$ and $t+h$. Let $\Phi$ denote the standard normal cumulative distribution function.

\begin{proposition}\label{prop:at}
Under Assumption~\ref{ass:rw}, for an active cycle and $h>0$,
\begin{equation}\label{eq:pat}
\Pr(|Y_{t+h}|>L_c\mid\mathcal F_t)
=\Phi(-D_t^+(h))+\Phi(-D_t^-(h)).
\end{equation}
\end{proposition}
\begin{proof}
The upper and lower events are $\varepsilon>D_t^+(h)$ and $\varepsilon<-D_t^-(h)$. They are disjoint, and their probabilities are the corresponding normal tails.
\end{proof}

In monitoring, the series often crosses its boundary before date $t+h$ and may return inside it by that date, so the probability in \eqref{eq:pat} understates the probability of at least one crossing between $t$ and $t+h$. The next result accounts for the whole path over that period.

\subsection{Probability of crossing within a horizon}\label{sec:within}

\begin{proposition}\label{prop:within}
Under Assumption~\ref{ass:rw}, the probability of reaching the upper boundary during $(t,t+h]$ is
\begin{equation}\label{eq:reflect}
\Pr\!\left(\max_{t<s\le t+h}Y_s\ge L_c\mid\mathcal F_t\right)
=2\Phi(-D_t^+(h)).
\end{equation}
The conditional probability $p_{\mathrm{cont},t}(h)$ of reaching either boundary satisfies
\begin{equation}\label{eq:pwithin}
\max\{2\Phi(-D_t^+(h)),2\Phi(-D_t^-(h))\}
\le p_{\mathrm{cont},t}(h)
\le\min\{1,2\Phi(-D_t^+(h))+2\Phi(-D_t^-(h))\}.
\end{equation}
\end{proposition}
\begin{proof}
The reflection principle gives the upper-boundary probability as twice the probability of ending above that boundary \citep{KaratzasShreve1991}. Applying the same argument to $-Y$ gives the lower-boundary probability. The probability of their union is at least either probability and no greater than their sum.
\end{proof}

The upper bound in \eqref{eq:pwithin} adds the probability of reaching the upper boundary to the probability of reaching the lower boundary. Paths which cross both boundaries within the horizon are thereby counted twice, so the sum exceeds the true probability by exactly the probability of such paths. This probability cannot exceed the probability of reaching the distant boundary. When the process is near to one boundary, the more distant boundary is seldom hit and the sum provides a good approximation to the actual probability of crossing. The exact result for continuous observation is given in \ref{app:exit}.

In practice, series are observed only at specific times. Consequently, crossings of a series may be missed if the series re-enters the region between successive observation times. This often happens, since a random process which attains some value will typically cross that value several times within a short period. Therefore, a continuity correction is required, and the one proposed by \citet{BroadieGlassermanKou1997} approximates this effect by moving each barrier outwards. When the series is observed once per period, the adjustment is $\beta\sigma$, where
\begin{equation}\label{eq:beta}
\beta=-\frac{\zeta(1/2)}{\sqrt{2\pi}}\approx0.5826.
\end{equation}
Combining this correction with the two one-sided probabilities gives the empirical forecasting formula
\begin{equation}\label{eq:pwithind}
\widehat p_t(h)=\min\left\{1,
2\Phi\!\left(-\frac{L_c+\beta\widehat\sigma_t-Y_t}{\widehat\sigma_t\sqrt h}\right)
+2\Phi\!\left(-\frac{L_c+\beta\widehat\sigma_t+Y_t}{\widehat\sigma_t\sqrt h}\right)\right\},
\end{equation}
for positive integer $h$. This expression updates with the series' position and estimated volatility while retaining $L_c$. It approximates the discretely observed crossing probability. Its accuracy depends on the barrier correction, the contribution of paths reaching both boundaries, and how well current volatility represents subsequent movements, particularly close to a boundary.

\subsection{Time to crossing}

Thus far, we provide the probability that a crossing will occur within a specified horizon. However, in many cases it is required to identify the horizon within which crossings occur with probability $p$. This horizon is obtained by solving the crossing probability for $h$, and for the nearer boundary the solution has a closed form.

\begin{proposition}\label{prop:time}
Let $d_t$ denote the movement still required to reach the nearer boundary at date $t$, $L_c-|Y_t|$, increased by the correction $\beta\widehat\sigma_t$ for monitoring at discrete dates,
\begin{equation}\label{eq:gap}
d_t=L_c+\beta\widehat\sigma_t-|Y_t|.
\end{equation}
Suppose that the volatility estimate $\widehat\sigma_t$ stays constant over the forecast horizon and that the farther boundary is ignored. Then, for a probability $p\in(0,1)$, the horizon within which the nearer boundary is crossed with probability $p$ is
\begin{equation}\label{eq:time}
\widetilde h_{\mathrm{near}}(p)=
\left(\frac{d_t}{\widehat\sigma_t z_p}\right)^2,
\qquad z_p=\Phi^{-1}(1-p/2).
\end{equation}
At $p=0.5$, this becomes $\widetilde h_{\mathrm{near}}(0.5)\approx2.20\,(d_t/\widehat\sigma_t)^2$.
\end{proposition}
\begin{proof}
By the term for the nearer boundary in \eqref{eq:pwithind}, the probability of a crossing within $h$ periods is
\[
P(h)=2\,\Phi\!\left(-\frac{d_t}{\widehat\sigma_t\sqrt h}\right).
\]
Since $d_t>0$, this probability increases continuously from $0$ to $1$ as $h$ increases from $0$ to infinity, so the equation $P(h)=p$ has exactly one solution. Dividing by two and using the symmetry $\Phi(-x)=1-\Phi(x)$ gives
\[
\Phi\!\left(\frac{d_t}{\widehat\sigma_t\sqrt h}\right)=1-\frac p2 .
\]
Applying $\Phi^{-1}$ to both sides gives $d_t/(\widehat\sigma_t\sqrt h)=z_p$, and therefore $\sqrt h=d_t/(\widehat\sigma_t z_p)$. Squaring both sides yields \eqref{eq:time}.
\end{proof}

Table~\ref{tab:time} evaluates \eqref{eq:time} as a real-valued horizon. Its outcome is $\mathbf 1\{\tau_t\le\widetilde h_{\mathrm{near}}(p)\}$, which records whether either boundary is crossed by that horizon. Because observed crossings occur on the integer grid, only those occurring no later than the calculated horizon are counted. The nominal $p$ provides a calibration reference for this approximation.

\subsection{Ranking}

The probability and the horizon describe a single series. A monitor who follows many series must also decide which of them to review first, and the natural rule is to order the series by their Distance to Drift. The following result states when this ordering agrees with the ordering by the probability in \eqref{eq:pat}.

\begin{proposition}\label{prop:rank}
For a given $L_c$, let $g=L_c-|Y_t|\in(0,L_c]$ denote the movement still required to reach the nearer boundary, let $s=\sigma\sqrt h$, and let $\pi$ denote the probability in \eqref{eq:pat}. Then
\begin{enumerate}[label=(\roman*)]
\item $\pi$ is non-increasing in $g$ when $s$ is held constant,
\item $\pi$ is increasing in $s$ when $g$ is held constant,
\item $\pi$ satisfies
\begin{equation}\label{eq:rankbounds}
\Phi(-\DD_t(h))\le\pi\le2\,\Phi(-\DD_t(h)).
\end{equation}
\end{enumerate}
\end{proposition}
\begin{proof}
The nearer boundary is at distance $g$ from the series and the farther boundary is at distance $2L_c-g$. The two distances in \eqref{eq:dpm} are therefore $g/s$ and $(2L_c-g)/s$, with $\DD_t(h)=g/s$, and \eqref{eq:pat} becomes
\[
\pi(g,s)=\Phi\!\left(-\frac{g}{s}\right)+\Phi\!\left(-\frac{2L_c-g}{s}\right).
\]
Let $\varphi$ denote the standard normal density.

(i) Differentiating with respect to $g$ gives
\[
\frac{\partial\pi}{\partial g}=\frac1s\left[\varphi\!\left(\frac{2L_c-g}{s}\right)-\varphi\!\left(\frac{g}{s}\right)\right].
\]
Since $g\le L_c$, we have $0<g\le2L_c-g$. The density $\varphi$ is decreasing on the positive half-line, so the bracket is not positive and $\partial\pi/\partial g\le0$, with equality only at $g=L_c$.

(ii) Differentiating with respect to $s$ gives
\[
\frac{\partial\pi}{\partial s}=\frac{g}{s^2}\,\varphi\!\left(\frac{g}{s}\right)+\frac{2L_c-g}{s^2}\,\varphi\!\left(\frac{2L_c-g}{s}\right).
\]
Both terms are positive, so $\partial\pi/\partial s>0$.

(iii) The second term of $\pi$ is not negative, which gives $\pi\ge\Phi(-g/s)=\Phi(-\DD_t(h))$. Since $2L_c-g\ge g$ and $\Phi$ is increasing, the second term is not larger than the first, which gives $\pi\le2\,\Phi(-g/s)=2\,\Phi(-\DD_t(h))$.
\end{proof}

When the farther tail is negligible, $\pi\approx\Phi(-\DD)$, so a smaller Distance to Drift corresponds approximately to a higher probability. Across heterogeneous positions, the second tail can change the ordering. For example, with $L_c=h=1$, a series at $Y_t=0$ with $\sigma=1/1.1$ has $\DD=1.1$ and a probability in \eqref{eq:pat} of approximately $0.2713$. A series at $Y_t=0.9$ with $\sigma=0.1$ has the smaller distance $\DD=1$ but a probability of approximately $0.1587$. The first series can reach either boundary with appreciable probability, whereas the second is exposed primarily to its nearer boundary. This distinction motivates separate empirical assessments of the distance score and its associated probability forecasts.

\subsection{Variance scaling as a diagnostic}\label{sec:valid}

The square-root-of-horizon scale in Distance to Drift follows from the linear growth of variance in the Gaussian benchmark. The variance ratio examines this property by comparing the variance of a change over several periods with that implied by one-period changes \citep{LoMacKinlay1988},
\begin{equation}\label{eq:vr}
\VR(h)=\frac{\operatorname{Var}(X_{t+h}-X_t)}{h\operatorname{Var}(X_{t+1}-X_t)}.
\end{equation}
It equals one under Assumption~\ref{ass:rw}. For stationary increments with autocorrelations $\rho_j$, it equals $1+2\sum_{j=1}^{h-1}(1-j/h)\rho_j$. Departures from one therefore summarise weighted serial dependence in changes.

\begin{proposition}[Conditional Gaussian variance adjustment]\label{prop:valid}
Suppose that, conditional on $\mathcal F_t$, the increment over horizon $h$ is normal with mean zero and variance $v_{t,h}>0$. For a positive one-period variance scale $\sigma^2$, define $r_{t,h}=v_{t,h}/(h\sigma^2)$. Then
\begin{equation}\label{eq:pvr}
\Pr(|Y_{t+h}|>L_c\mid\mathcal F_t)=
\Phi\!\left(-\frac{D_t^+(h)}{\sqrt{r_{t,h}}}\right)
+\Phi\!\left(-\frac{D_t^-(h)}{\sqrt{r_{t,h}}}\right).
\end{equation}
Relative to \eqref{eq:pat}, the probability is lower for $r_{t,h}<1$ and higher for $r_{t,h}>1$.
\end{proposition}
\begin{proof}
Standardise the two events by $\sqrt{v_{t,h}}$. Both distances are positive, so each tail probability increases with $r_{t,h}$.
\end{proof}

The adjustment concerns the conditional variance of the change over the horizon. An unconditional variance ratio can supply it only when a model justifies that connection. A ratio near one does not establish Gaussian tails or constant conditional volatility, and this variance alone does not determine the path distribution needed for crossing forecasts. We therefore use the variance ratio to assess the scaling assumption, with crossing calibration evaluated separately.

\subsection{Boundary calibration across cycles}\label{sec:limit}

We now describe how the boundary for a new cycle is determined. Let $T$ be the review horizon, the number of periods after which the boundary is re-examined. Further, let $\alpha$ be the probability of crossing the boundary within $T$ periods that the monitor is willing to accept. For instance, if $\alpha=0.10$, then the boundary should be crossed in around one out of every ten review periods. The boundary is then chosen so that this probability is met.

\begin{corollary}[Approximate Gaussian boundary]\label{cor:limit}
At the start of a cycle, $Y_c=0$. Using a one-period volatility scale $\sigma_c>0$, solving the two-boundary approximation for a target $\alpha\in(0,1)$ gives
\begin{equation}\label{eq:limit}
L_c(\alpha,T)=\sigma_c\left[\Phi^{-1}(1-\alpha/4)\sqrt T-\beta\right],
\end{equation}
provided the bracket is positive.
\end{corollary}
\begin{proof}
At the cycle's start, the corrected distances to both boundaries coincide. Setting $4\Phi(-(L_c+\beta\sigma_c)/(\sigma_c\sqrt T))=\alpha$ and solving for $L_c$ gives \eqref{eq:limit}.
\end{proof}

Under the Gaussian benchmark, $\sigma_c=\sigma$. The empirical implementation estimates the scale using an exponentially weighted average of prior changes in series $i$,
\begin{equation}\label{eq:ewma}
\widehat\sigma^2_{E,i,t}=\lambda\widehat\sigma^2_{E,i,t-1}
+(1-\lambda)(\Delta X_{i,t})^2,\qquad \lambda=0.94.
\end{equation}
For $T=130$, the multiplier in brackets is approximately $25.0$ at $\alpha=0.05$ and $21.8$ at $\alpha=0.10$. Even this Gaussian construction produces different boundary widths across cycles when their initial volatility estimates differ. Its calibration inherits the approximations in the crossing formula and can be affected by heavy tails, volatility changes, and estimation error.

The feedback procedure also adapts the multiplier using the largest departures observed in the past. For a past cycle origin $s$, define the \emph{standardised largest departure} as
\begin{equation}\label{eq:excursion}
M_{i,s}=\frac{\max_{1\le j\le T}|X_{i,s+j}-X_{i,s}|}{\widehat\sigma_{E,i,s}}.
\end{equation}
A boundary $k\widehat\sigma_{E,i,s}$ is crossed within that horizon exactly when $M_{i,s}>k$. The distribution of past values of $M_{i,s}$ therefore connects boundary width directly to the frequency of observed crossings.

\begin{definition}\label{def:feedback}
At cycle origin $c$, let $\mathcal M_c$ contain the standardised largest departures of the monitored group whose origins lie in the preceding window of $B$ periods and whose review horizons are completed, $s+T\le c$. Let $k_c(\alpha)$ be an empirical $(1-\alpha)$ quantile of this collection. The \emph{feedback boundary} assigned to series $i$ is
\begin{equation}\label{eq:feedback}
L_{i,c}(\alpha,T)=\widehat\sigma_{E,i,c}\,k_c(\alpha).
\end{equation}
The implementation uses a five-year window and the Gaussian multiplier when fewer than $100$ completed values are available. The resulting $L_{i,c}$ is retained until that cycle ends.
\end{definition}

Both an initial measure of volatility for a series and the most recent largest departures of the group are used to determine this rule. As a new cycle commences, new data is added to and older data removed from the window used to calculate the multiplier, which changes whenever the $(1-\alpha)$ quantile of the values in the window changes. No results from a review horizon that has not yet ended are used. However, during a cycle, further modifications to the multiplier do not affect that cycle's boundary.

The calibration logic can be made precise under an idealised rank argument. Suppose $n$ past values and a new value of $M$ are exchangeable and have no ties, and use the order statistic $M_{(j)}$ with $j=\lceil n(1-\alpha)\rceil$. The rank of the new value among all $n+1$ values is uniform, giving
\begin{equation}\label{eq:rankcoverage}
\Pr(M_{\mathrm{new}}>M_{(j)})=\frac{n+1-j}{n+1},
\qquad
\left|\Pr(M_{\mathrm{new}}>M_{(j)})-\alpha\right|\le\frac{1}{n+1}.
\end{equation}
This is a marginal result for the stated order-statistic convention. Overlapping review horizons, common shocks, and changing market conditions need not satisfy exchangeability. The literature on adaptive and sequential conformal prediction develops additional constructions for such settings \citep{GibbsCandes2021,BarberEtAl2023,XuXie2023}. We assess the present rolling-quantile rule through its subsequent crossing frequencies. Its population target is a quantile of the standardised, discretely observed maximum, rather than necessarily the approximate Gaussian multiplier in \eqref{eq:limit}.

The boundary construction also clarifies the ranking benchmark. Define \emph{relative proximity} as $u_t=|Y_t|/L_c$, so that $1-u_t$ is the movement still required as a fraction of the boundary. Suppressing the series index in \eqref{eq:feedback},
\begin{equation}\label{eq:relativegap}
\widehat\DD_t(h)=(1-u_t)\,\frac{k_c(\alpha)\widehat\sigma_{E,c}}{\widehat\sigma_t\sqrt h}.
\end{equation}
Increasing relative proximity and decreasing Distance to Drift give the same risk ordering when the multiplicative factor is common across the observations being ranked. In a pooled comparison, differences arise from the ratio of initial to current volatility and from variation in the multiplier across cycle origins. The empirical AUC comparison consequently tests whether this additional scaling improves discrimination beyond relative proximity alone.

\subsection{Measurement error and probability recalibration}\label{sec:ext}

When the monitored quantity is measured with error, its underlying position relative to $L_c$ must also be estimated. Suppose the initial value is known and the recorded departure is $\widehat Y_t=Y_t+e_t$, with independent, zero-mean measurement errors of variances $v_t$, also independent of state innovations. Under the Gaussian benchmark,
\[
\operatorname{Var}(\widehat Y_{t+h}-\widehat Y_t)=h\sigma^2+v_{t+h}+v_t.
\]
This unconditional identity does not determine the conditional state given the observations. Under a linear Gaussian state-space model, let $\mu_t$ and $P_t$ be the filtered mean and variance of $Y_t$ given the observed history. The latent value at date $t+h$ then has conditional mean $\mu_t$ and variance $P_t+h\sigma^2$, giving
\begin{equation}\label{eq:ddnoise}
\DD^{\mathrm{latent}}_t(h)=\frac{L_c-|\mu_t|}{\sqrt{P_t+h\sigma^2}},
\qquad |\mu_t|<L_c.
\end{equation}
The corresponding probability of lying outside the boundary uses both signed distances and this same variance. A future recorded score additionally includes $v_{t+h}$. If the initial value is uncertain, its joint uncertainty with the current state must also be represented. First-crossing forecasts require a corresponding path calculation, including any conditioning on previous latent survival. This extension describes how measurement uncertainty enters the framework and is separate from the financial evaluation.

\paragraph{Non-normal changes and crossing calibration.}
For a given horizon, let $G_{t,h}$ be the continuous conditional cumulative distribution function of $(Y_{t+h}-Y_t)/(\sigma\sqrt h)$. Then
\begin{equation}\label{eq:nonnormal}
\Pr(|Y_{t+h}|>L_c\mid\mathcal F_t)
=1-G_{t,h}(D_t^+(h))+G_{t,h}(-D_t^-(h)).
\end{equation}
The two tails can be expressed using one upper-tail function when $G_{t,h}$ is symmetric. This identity accommodates a non-normal distribution, but a crossing probability additionally depends on the joint evolution of the series over the horizon.

For crossing forecasts, we instead estimate the historical relationship between the formula probability $q_{t,h}=\widehat p_t(h)$ and the realised indicator $Z_{t,h}=\mathbf 1\{\tau_t\le h\}$. A non-decreasing function $m_{a,h}(q)$ is fitted by isotonic regression separately for each sample $a$ and horizon $h$ \citep{ZadroznyElkan2002}. Training uses cycles that end before the sample's split date, and each fitted map is held fixed during evaluation. The calibrated forecast is $m_{a,h}(q_{t,h})$. This adjustment changes the probability assigned to an existing crossing event, whereas the feedback rule changes the boundary assigned to a new cycle. Their separate evaluation distinguishes control of average crossing frequency from the accuracy of forecasts issued as that event approaches.

\section{Empirical results}\label{sec:emp}

We explore whether the theory can be used to support a process of monitoring when real data do not fully satisfy its assumptions, such as normally distributed changes and constant volatility. Ideally, an appropriately specified monitoring boundary will be crossed as often as the chosen probability $\alpha$ implies, for example in about one cycle out of ten when $\alpha=0.10$. Further, during each monitoring cycle, information will be provided on both the probability and timing at which a boundary may be crossed. Finally, an effective monitoring scheme will assist in identifying which time series require further examination. Even when a well-specified monitoring boundary has been successfully implemented for completed cycles, there may be specific situations where the corresponding probabilities understate the risk of a crossing. Using data on stocks, exchange rates, cryptocurrencies and market indicators, we evaluate these issues for a range of different levels of volatility, fat-tailedness and number of observations.

\subsection{Data}

Equity data are obtained from the CRSP database through Wharton Research Data Services (WRDS), crypto data from Yahoo Finance, and exchange rate and market indicator data from the FRED database of the Federal Reserve Bank of St. Louis\footnote{The code that downloads the data and reproduces all tables and figures is available at \url{https://github.com/abdullahkarasan/distance-to-drift}.}. For equities, we include the 102 firms in the S\&P~100 index as of 2025 and obtain their daily prices from the CRSP database, adjusted for splits and dividends, from January 2006 to December 2025. Exchange rates include 23 non-dollar currencies from the Federal Reserve's H.10 release and cover January 1999 to December 2025. There are 40 crypto price series (in USD) from January 2018 to December 2025. All seven days of data are included for crypto.

Eight market indicators are analysed from January 2004 to December 2025. These are the VIX index, the spreads of the 10-year Treasury yield over the 2-year and 3-month yields, the Baa and Aaa corporate yield differences compared to the 10-year Treasury yield, the 5- and 10-year breakeven inflation rates, and the 10-year real yield. Both equities and exchange rates are analysed using log-transformed data so that changes can be compared consistently across time within each series. Market indicators are analysed in their original form, since they are already rates, differences and indexes.

Series are included if they start within 10 days of the initial date of the relevant data period and finish within 10 days of the final date. Series are excluded if there is any period of more than 10 days where data are missing. Under these criteria, 15 equities whose data commence later than January 2006 and three crypto series are removed. Further, exchange rates for China, Hong Kong, Malaysia, Sri Lanka and Venezuela are excluded since for much of the analysed period they were fixed (or tightly controlled) against the dollar. During such periods, realised volatility provides a different assessment of risk than in more flexible exchange rate regimes. Altogether, 87 equities, 18 exchange rates, 37 crypto-assets and 8 market indicators (150 series) provide around 712,000 daily data points. Series meeting these criteria have adequate data for analysis across the relevant periods.

\begin{table}[!ht]\centering\small
\caption{Main statistics of the daily changes. Volatility, excess kurtosis, the frequency of changes beyond four standard deviations relative to the normal distribution, and the first autocorrelation of squared changes are medians across the series of a sample. Cycles and forecasts refer to the evaluation period.\label{tab:data}}
\setlength{\tabcolsep}{4pt}
\begin{tabularx}{\textwidth}{>{\raggedright\arraybackslash}p{4.3cm}CCCC}
\toprule
 & \textbf{Stocks} & \textbf{Exchange rates} & \textbf{Crypto\-currencies} & \textbf{Market indicators}\\
\midrule
Source & CRSP & FRED (H.10) & Yahoo Finance & FRED\\
Series & 87 & 18 & 37 & 8\\
Period & 2006--2025 & 1999--2025 & 2018--2025 & 2004--2025\\
Observations per series & 5031 & 6770 & 2922 & 5503\\
Annualised volatility & 0.29 & 0.10 & 1.11 & --\\
Excess kurtosis & 11.5 & 7.5 & 11.0 & 15.6\\
Changes beyond $4\sigma$, relative to normal & 110 & 68 & 103 & 96\\
Autocorrelation of squared changes & 0.21 & 0.14 & 0.15 & 0.19\\
Evaluation period & 2016--2025 & 2013--2025 & 2022--2025 & 2015--2025\\
Cycles & 9{,}483 & 2{,}574 & 2{,}146 & 968\\
Forecasts & 408{,}830 & 111{,}159 & 94{,}208 & 41{,}815\\
\bottomrule
\end{tabularx}
\end{table}

Table~\ref{tab:data} provides summaries. For the cryptocurrency data we scale daily volatility by $\sqrt{365}$ and for the other data sets by $\sqrt{252}$. Annualised volatilities range from 0.10 for exchange rates to 1.11 for cryptocurrencies. As described in the Introduction, these differences prompt us to recognise two different types of boundary, one representing a fixed economic tolerance and another which aims to produce a specified proportion of crossings. The daily data also exhibit fat tails, with excess kurtosis between 7.5 and 15.6, and movements exceeding four standard deviations occur between 68 and 110 times more frequently than would be expected under a normal distribution. Moreover, volatility is persistent, so that days with high volatility tend to be followed by further days with high volatility. Both of these features differ from Assumption~\ref{ass:rw}, and so the data are analysed under less favourable circumstances than those assumed in deriving the theory.

\subsection{Design}

A new cycle begins every 21 observations, with a boundary fixed at its origin for a review horizon of $T=130$ observations. Each cycle is followed for 240 observations or until its first crossing. Every fifth observation, volatility is estimated from the preceding 60 daily changes and crossing probabilities are computed for $h=5$, $15$, $30$, and $60$. These intervals are calendar days for cryptocurrencies and observed trading or business days for the other samples. Lead times and forecast horizons below use the same sample-specific units.

Probability forecasts use the two-boundary approximation in \eqref{eq:pwithind}. Timing forecasts use the one-boundary closed form $\widetilde h_{\mathrm{near}}(p)$ in \eqref{eq:time}, retained as a real number without rounding up. In every case the cycle's reference and boundary remain fixed as forecast volatility and the series evolve.

The split dates are 1 January 2016 for equities, 1 January 2013 for exchange rates, 1 January 2022 for cryptocurrencies, and 1 January 2015 for market indicators. Earlier observations initialise the feedback boundary. The isotonic probability maps are fitted separately by sample and horizon using cycles that end before the relevant split, ensuring that their outcomes are already known. Evaluation uses cycles beginning after the split. During evaluation, the probability maps remain fixed and feedback boundaries are updated using only largest departures whose review horizons have ended. This design produces 15{,}171 evaluation cycles and approximately 656{,}000 forecasts. All four evaluation samples cover the inflation and monetary tightening shocks of 2022, while three also include the COVID-19 turmoil of 2020.

Cycles overlap, forecasts within a cycle share its evolving history, and financial series respond to common market conditions. We therefore report pointwise 95\% intervals from a bootstrap that resamples blocks of seven consecutive cycle-start dates. This organisation recognises that the effective information comes from repeated market episodes rather than from 656{,}000 independent forecasts.

\begin{figure}[!ht]\centering
\includegraphics[width=\textwidth]{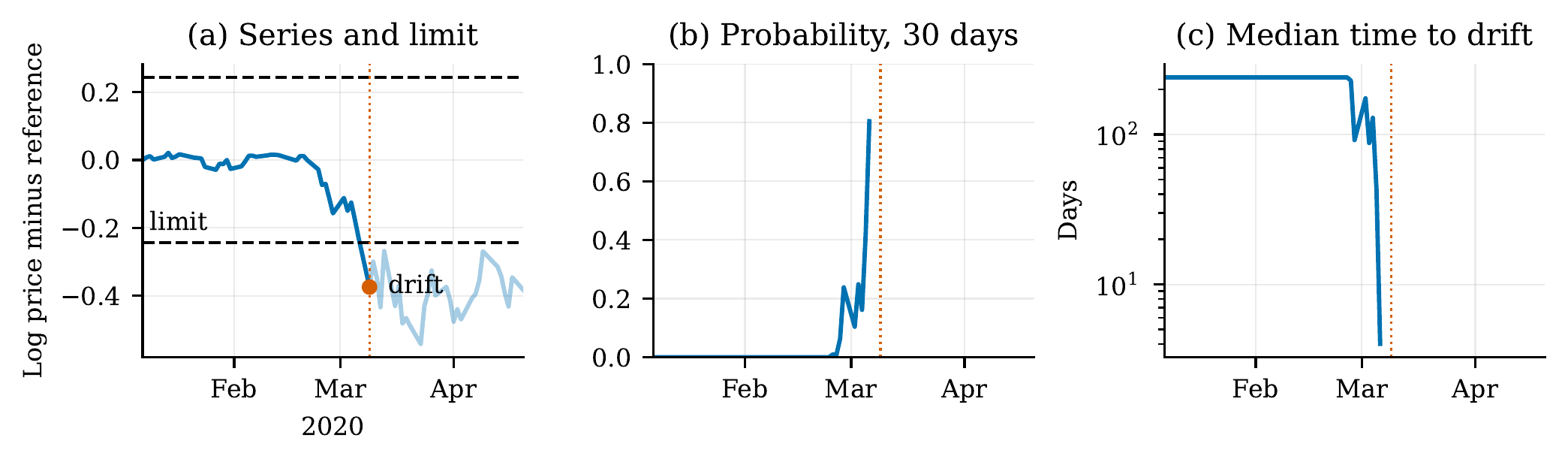}
\caption{One monitoring cycle for JPMorgan Chase from 7 January 2020 with the feedback boundary for $\alpha=0.10$. The dotted vertical line marks the crossing on 9 March 2020.\label{fig:example}}
\end{figure}

As shown in Figure~\ref{fig:example}, for JPMorgan Chase the cycle commencing on 7 January 2020 has a 0.243 log-unit feedback boundary (corresponding to a fall of 22\% or a rise of 28\% relative to the reference price) for $\alpha=0.10$. For the initial 5 weeks the price remains close to the reference value and the probability of crossing within 30 days is less than 0.001. The median time to crossing is greater than 200 days. Later, as the market falls in late February, the 30-day crossing probability increases to 0.05 just seven trading days prior to crossing on 9 March and then to 0.81 on the day before. At this point the median time to crossing reduces to just 4 days. As the series approaches its feedback boundary, the gap narrows and the rising probability further supports the need for an alert to be issued. Additionally, the reduced median time to crossing suggests that an earlier re-examination may be appropriate. The following subsections assess how well such signals perform across all cycles.

\subsection{Boundary calibration}

The signals illustrated above depend on the boundary defining a monitoring event. We therefore begin by examining whether boundaries constructed for different target crossing probabilities deliver the corresponding frequencies in the evaluation sample. Table~\ref{tab:limit} reports results for $\alpha=0.05$, $0.10$, and $0.25$, which serve as illustrative calibration settings spanning different monitoring intensities. Each value specifies the intended probability of crossing within the review horizon. The table reports the observed crossing frequency divided by $\alpha$, so a ratio of one indicates that the target is met, while values above one indicate more frequent crossings than intended. This comparison assesses average calibration across evaluation cycles, allowing conditional crossing probabilities to vary with market conditions.

\begin{table}[!ht]\centering\small
\caption{Observed crossing frequency within the review horizon divided by the target crossing probability $\alpha$. The 95\% intervals are in brackets.\label{tab:limit}}
\begin{tabularx}{\textwidth}{llCCC}
\toprule
\textbf{Sample} & \textbf{Boundary} & $\boldsymbol{\alpha=0.05}$ & $\boldsymbol{\alpha=0.10}$ & $\boldsymbol{\alpha=0.25}$\\
\midrule
Stocks & Normal multiplier & 2.43 [1.71, 3.36] & 1.78 [1.34, 2.27] & 1.26 [1.04, 1.51]\\
 & Feedback boundary & 1.15 [0.54, 2.00] & 1.07 [0.66, 1.62] & 1.01 [0.78, 1.25]\\
Exchange rates & Normal multiplier & 2.43 [1.47, 3.55] & 1.71 [1.18, 2.28] & 1.15 [0.86, 1.42]\\
 & Feedback boundary & 1.19 [0.46, 2.12] & 1.12 [0.57, 1.78] & 1.04 [0.73, 1.34]\\
Cryptocurrencies & Normal multiplier & 2.68 [1.60, 3.83] & 1.99 [1.35, 2.69] & 1.35 [1.00, 1.71]\\
 & Feedback boundary & 0.85 [0.38, 1.37] & 0.90 [0.47, 1.40] & 1.01 [0.71, 1.32]\\
Market indicators & Normal multiplier & 3.02 [1.84, 4.51] & 2.03 [1.30, 2.79] & 1.29 [1.00, 1.63]\\
 & Feedback boundary & 1.14 [0.33, 2.36] & 0.98 [0.46, 1.66] & 1.02 [0.71, 1.36]\\
\bottomrule
\end{tabularx}
\end{table}

Table~\ref{tab:limit} shows that the Gaussian boundary of Corollary~\ref{cor:limit} is crossed more frequently than its target in all four samples. At $\alpha=0.05$, the reported observed-to-target ratios imply frequencies of approximately 12.15\% for stocks and exchange rates, 13.40\% for cryptocurrencies, and 15.10\% for market indicators. These percentages are obtained by multiplying the printed ratios by 0.05. Each of the four corresponding 95\% intervals lies above one, indicating excess crossings relative to the target. The relative discrepancies diminish as $\alpha$ rises. Heavy tails, volatility variation, and volatility estimation error can all contribute to these departures, but the comparison does not isolate their effects.

The empirical feedback boundary of Definition~\ref{def:feedback} delivers frequencies substantially closer to the targets. Across the four samples and three probabilities, the twelve ratios range from 0.85 to 1.19. The extremes occur for cryptocurrencies and exchange rates at $\alpha=0.05$, corresponding to frequencies of 4.25\% and 5.95\%. Every feedback interval includes one, although several are wide enough to leave material uncertainty about the precision of calibration. The evidence supports improved average calibration of the boundary-setting rule over the evaluation samples.

\begin{figure}[!ht]\centering
\includegraphics[width=\textwidth]{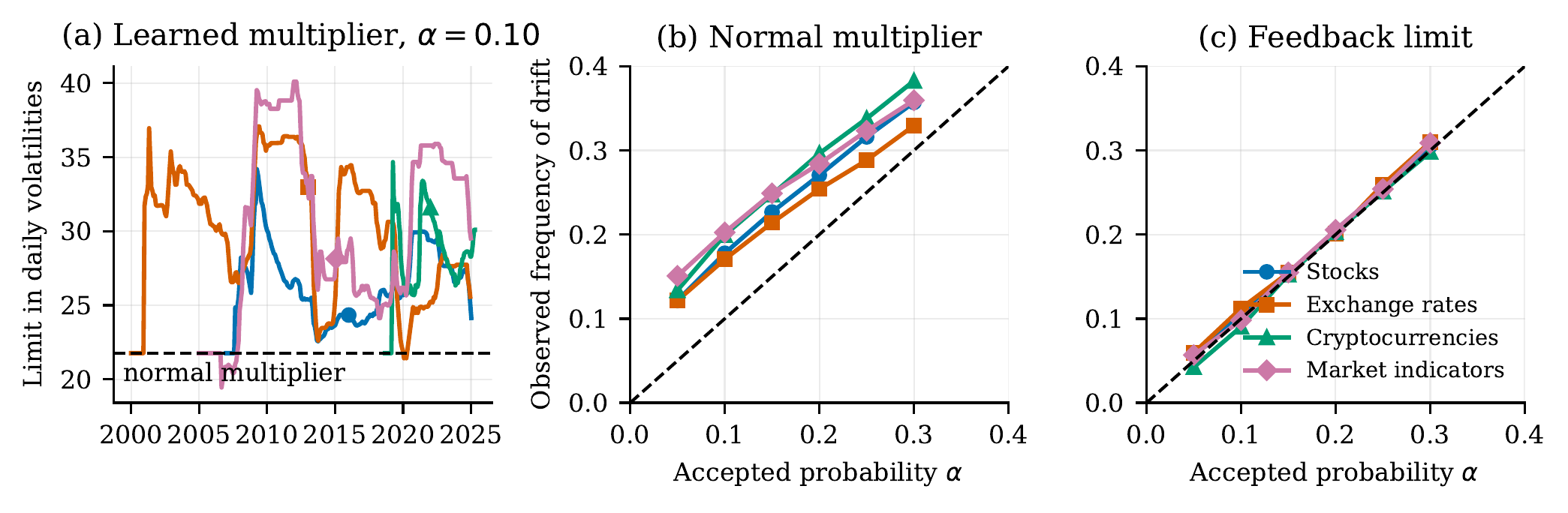}
\caption{Panel (a) shows the learned multiplier at $\alpha=0.10$, with markers indicating the start of evaluation and the dashed line the Gaussian benchmark. Panels (b) and (c) plot observed crossing frequencies within the review horizon against target probabilities for the normal multiplier and the feedback boundary, respectively. Their dashed diagonals represent equality of target and observed frequency.\label{fig:limit}}
\end{figure}

Panels (b) and (c) of Figure~\ref{fig:limit} display the comparison at six target probabilities, from 0.05 to 0.30 in increments of 0.05. The horizontal axis gives the target $\alpha$ and the vertical axis the observed crossing frequency within the review horizon. In panel (b), all four curves for the normal multiplier lie above the diagonal, showing that its boundaries are crossed too frequently throughout the displayed range. In panel (c), the feedback curves track the diagonal more closely, indicating that the empirical widths better match the intended frequencies. The adjustment changes the boundaries themselves. It therefore demonstrates improved control of crossing frequency, rather than a reduction in risk against an unchanged economic tolerance.

Panel (a) of Figure~\ref{fig:limit} shows how the boundary widths evolve at $\alpha=0.10$. After initialisation at the normal multiplier of approximately 21.8 daily volatilities, the learned multipliers vary considerably and remain above that benchmark for much of the displayed history. Their evaluation-period averages range from 26.7 to 30.1 across the four samples. Because the multiplier is a rolling quantile of completed standardised largest departures, its path reflects the entry of new market episodes and the removal of older ones from the five-year window. Persistent differences from the normal benchmark indicate that origin volatility alone does not account for the observed size of movements over the review horizon.

Average calibration also leaves substantial variation in the timing of monitoring demands. The 10\% of start dates with the most crossings account for 42\% of stock crossings, 57\% of exchange-rate crossings, 38\% of cryptocurrency crossings, and 57\% of indicator crossings. No series crosses in cycles originating on 12\%, 51\%, 34\%, and 62\% of start dates, respectively. A common average frequency can therefore coexist with concentrated review workloads during particular market episodes. Upper-boundary crossings account for 53\%, 71\%, 77\%, and 59\% of crossings in the four samples, making both directions relevant to the monitoring exercise.

\subsection{Crossing probabilities}

Forecasts are assessed using the feedback boundary with $\alpha=0.10$. Table~\ref{tab:prob} separates the level of the forecast probabilities from their accuracy. The predicted-to-observed (P/O) ratio relates the mean forecast probability to the observed frequency of crossings. Brier skill assesses how much better (or worse) forecasts are than a post-hoc reference which assigns a constant value equal to the observed frequency to every forecast. The two measures can disagree, since forecasts may understate the overall frequency of crossings while still assigning higher probabilities to the series that are more likely to cross.

\begin{table}[!ht]\centering\footnotesize
\caption{Probability of crossing within $h$ observations under the feedback boundary with $\alpha=0.10$. P/O is the average predicted probability divided by the observed frequency, with 95\% intervals in brackets. AUC is the area under the ROC curve, pooled within each sample and horizon. The comparator is relative proximity $|Y_t|/L_c$, for which larger values indicate greater proximity to a boundary.\label{tab:prob}}
\setlength{\tabcolsep}{3pt}\begin{tabular*}{\textwidth}{@{\extracolsep{\fill}}lccccccc}
\toprule
\textbf{Sample} & $\boldsymbol{h}$ & \textbf{Obs.} & \textbf{P/O,} & \textbf{P/O,} & \textbf{Brier} & \textbf{AUC,} & \textbf{AUC,}\\
 & & \textbf{(\%)} & \textbf{formula} & \textbf{map} & \textbf{skill} & \textbf{DD} & $\boldsymbol{|Y|/L}$\\
\midrule
Stocks & 5 & 0.6 & 0.88 [0.75, 1.02] & 0.92 [0.79, 1.07] & 0.24 & 0.973 & 0.955\\
 & 15 & 1.9 & 0.89 [0.77, 1.05] & 0.92 [0.78, 1.08] & 0.24 & 0.926 & 0.899\\
 & 30 & 3.7 & 0.88 [0.75, 1.05] & 0.94 [0.79, 1.13] & 0.21 & 0.879 & 0.858\\
 & 60 & 7.4 & 0.84 [0.71, 1.03] & 0.97 [0.82, 1.19] & 0.18 & 0.830 & 0.805\\
Exchange rates & 5 & 0.6 & 0.64 [0.55, 0.83] & 1.06 [0.89, 1.40] & 0.27 & 0.984 & 0.975\\
 & 15 & 1.7 & 0.64 [0.53, 0.83] & 1.16 [0.93, 1.61] & 0.28 & 0.955 & 0.935\\
 & 30 & 3.4 & 0.63 [0.52, 0.86] & 1.23 [0.97, 1.84] & 0.26 & 0.917 & 0.889\\
 & 60 & 7.0 & 0.63 [0.48, 0.92] & 1.29 [0.95, 1.99] & 0.22 & 0.849 & 0.806\\
Cryptocurrencies & 5 & 0.4 & 0.72 [0.59, 0.97] & 1.22 [0.95, 1.78] & 0.19 & 0.963 & 0.952\\
 & 15 & 1.3 & 0.85 [0.66, 1.25] & 1.33 [0.98, 2.04] & 0.11 & 0.900 & 0.878\\
 & 30 & 2.7 & 0.92 [0.68, 1.46] & 1.37 [0.98, 2.12] & 0.08 & 0.832 & 0.798\\
 & 60 & 5.4 & 0.97 [0.68, 1.62] & 1.42 [0.94, 2.34] & 0.03 & 0.759 & 0.701\\
Market indicators & 5 & 0.6 & 0.63 [0.52, 0.79] & 0.99 [0.79, 1.30] & 0.19 & 0.958 & 0.936\\
 & 15 & 1.8 & 0.64 [0.51, 0.84] & 0.93 [0.73, 1.26] & 0.20 & 0.884 & 0.841\\
 & 30 & 3.6 & 0.62 [0.47, 0.85] & 0.94 [0.70, 1.36] & 0.18 & 0.841 & 0.790\\
 & 60 & 7.3 & 0.59 [0.46, 0.82] & 0.93 [0.68, 1.38] & 0.15 & 0.814 & 0.760\\
\bottomrule
\end{tabular*}
\end{table}

Positive Brier skill is obtained for all sixteen sample--horizon combinations. For stocks, exchange rates and market indicators, skill is between 0.15 and 0.28, showing that useful information is contained in the forecasts to improve on just using the overall probability of an event occurring. Cryptocurrency forecasts also outperform this benchmark. However, skill declines from 0.19 at 5 days to just 0.03 at 60 days. For stocks, the ratios of predicted to observed frequencies are between 0.84 and 0.89, and their intervals include 1 in each case. In contrast, both exchange rates and market indicators show ratios around 0.6, and their intervals do not include 1 at any horizon. Hence, in these two samples the forecasts are informative but considerably under-predict the frequency of crossings. The impact of this will depend on how forecasts are used.

\begin{figure}[!ht]\centering
\includegraphics[width=\textwidth]{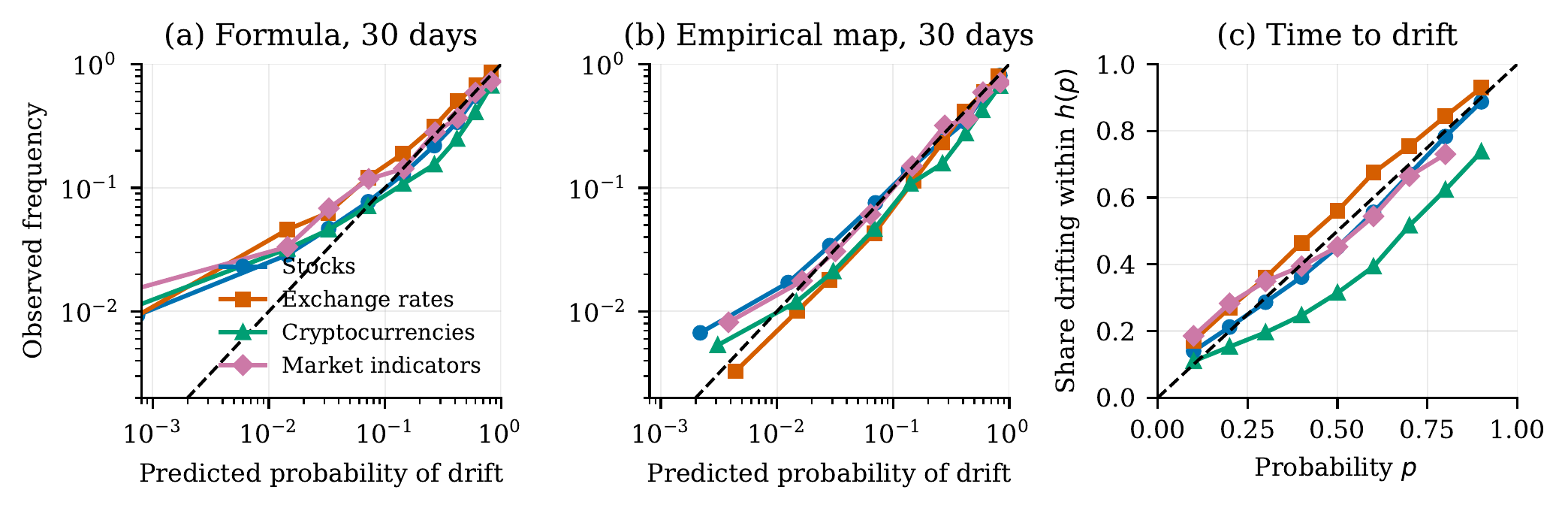}
\caption{Panels (a) and (b) group the 30-observation forecasts by the predicted probability, on logarithmic axes. Panel (c) reports the share followed by a crossing within the real-valued one-boundary forecast $\widetilde h_{\mathrm{near}}(p)$, without rounding up.\label{fig:prob}}
\end{figure}

As shown in Panel (a) of Figure~\ref{fig:prob}, the under-prediction is not uniform across the range of forecast probabilities. Both stock and market indicator 30-day forecasts above 0.05 are fairly well aligned with the line of equality, whilst exchange rate forecasts tend to be above it and cryptocurrency forecasts below. Most notably, forecasts below 0.01 comprise between 78\% and 85\% of all forecasts. On average these have a predicted probability of around 0.001, but the observed frequency of crossings is between 0.008 and 0.014. Whilst individual probabilities are low, the large number of such forecasts means that they contribute between 19\% and 33\% of later crossings. Therefore, calibration in low-probability states has a material effect on the overall reliability of the forecasts.

Many of these crossings occur in series that begin well away from their boundaries and then undergo a small number of particularly large movements. The ratio of realised to estimated variances for the next 60 observations has a median between 0.91 and 0.98 but a mean between 1.25 and 1.65. This suggests that periods of rapid increases in variance can be particularly important, even when the median ratio is near 1. Consequently, a volatility measure derived from recent data can result in significant remaining risk in states where the analytical probability of crossing is extremely low. These findings point to a shortcoming of the approach for the analysed data sets, but do not indicate whether or not such periods of high volatility might have been recognised using the information available when the forecasts were made.

The isotonic maps in Subsection~\ref{sec:ext} use pre-split crossing outcomes to adjust the formula probabilities separately for each sample and horizon. Panel (b) of Figure~\ref{fig:prob} shows the resulting improvement among initially low-probability observations. At the aggregate level, the predicted-to-observed ratios move to 0.92--0.99 for stocks and market indicators. For exchange rates, they rise to 1.06--1.29, reducing the magnitude of the average error while changing its direction. Cryptocurrencies behave differently. Their mapped ratios of 1.22--1.42 are generally farther from one than the corresponding formula ratios. All sixteen mapped intervals contain one, but the point estimates show that recalibration transfers unevenly across samples. Historical event frequencies improve probability levels in several markets while providing a less reliable adjustment for the cryptocurrency evaluation period.

An explicit alert rule translates these forecasts into advance notice of crossings. When an alert is issued at the first forecast with a 30-observation crossing probability of at least 0.25, it precedes 97\% of stock crossings, 99\% of exchange-rate crossings, 93\% of cryptocurrency crossings, and 87\% of indicator crossings. Median lead times are 22 trading days for equities, 16 observed business days for exchange rates, 14 calendar days for cryptocurrencies, and 16 observed business days for indicators. At least five observations of notice are available in 81\%, 83\%, 72\%, and 69\% of crossings, respectively. Among cycles ending without a crossing, 27\%, 17\%, 22\%, and 18\% generate at least one alert during their 240-observation window. The rule therefore identifies many approaching events early enough to support a review, with additional reviews arising in cycles that remain within their boundaries.

\subsection{Time to crossing}

Table~\ref{tab:time} evaluates the real-valued one-boundary timing approximation $\widetilde h_{\mathrm{near}}(p)$ from Proposition~\ref{prop:time} at $p=0.25$, $0.50$, and $0.75$. For each forecast, the outcome is whether either boundary is crossed by that predicted horizon. The calculation retains the closed-form horizon without rounding it up and includes only forecasts whose predicted horizon falls within the remaining observation window. Median horizons among these eligible forecasts range from 54 to 73 observation periods. Panel (c) of Figure~\ref{fig:prob} extends the comparison to nine values of $p$. This exercise tests how well a tractable one-boundary timing approximation describes the two-sided monitoring event in the observed markets.

\begin{table}[!ht]\centering\small
\caption{Observed fraction of either-boundary crossings within the real-valued one-boundary timing forecast $\widetilde h_{\mathrm{near}}(p)$, under the feedback boundary with $\alpha=0.10$. Horizons are not rounded up. The nominal probability $p$ is the calibration reference. Only forecasts with horizons within the remaining observation window are included. The 95\% intervals are in brackets.\label{tab:time}}
\begin{tabularx}{\textwidth}{lCCC}
\toprule
\textbf{Sample} & $\boldsymbol{p=0.25}$ & $\boldsymbol{p=0.50}$ & $\boldsymbol{p=0.75}$\\
\midrule
Stocks & 0.25 [0.21, 0.29] & 0.45 [0.41, 0.50] & 0.73 [0.70, 0.77]\\
Exchange rates & 0.31 [0.21, 0.39] & 0.56 [0.44, 0.65] & 0.78 [0.66, 0.87]\\
Cryptocurrencies & 0.17 [0.10, 0.28] & 0.31 [0.20, 0.47] & 0.55 [0.40, 0.69]\\
Market indicators & 0.32 [0.25, 0.38] & 0.45 [0.32, 0.58] & 0.71 [0.58, 0.79]\\
\bottomrule
\end{tabularx}
\end{table}

For stocks, exchange rates, and indicators, observed frequencies differ from the nominal probabilities by no more than 0.07 across the nine comparisons. At the median, the frequencies are 0.45, 0.56, and 0.45, respectively. Thus, despite the simplicity of the one-boundary expression, the corresponding horizons provide a useful approximation to the timing of the two-sided event in these samples. Their interpretation is probabilistic across forecasts, with the intervals describing uncertainty about realised coverage.

Cryptocurrency crossings arrive later than the approximation suggests. Observed frequencies of 0.17, 0.31, and 0.55 fall below the nominal 0.25, 0.50, and 0.75, with only 31\% of eligible forecasts followed by a crossing within the predicted median horizon. Under the continuous Brownian benchmark, including the opposite boundary increases the probability of a crossing within a given horizon, so its omission alone would not explain this direction of discrepancy. The result points to a mismatch between the timing approximation and cryptocurrency dynamics over the evaluation period, consistent with the overprediction visible at higher formula probabilities in Figure~\ref{fig:prob}.

\subsection{Ranking series by crossing risk}

We test whether Distance to Drift ranks series by their risk of crossing better than relative proximity $u_t=|Y_t|/L_c$, for which larger values indicate a series closer to its boundary. AUCs are obtained by pooling forecasts within each sample and horizon (final two columns of Table~\ref{tab:prob}). Relative proximity already accounts for the effect of differing volatilities at the start of the cycle. Distance to Drift further accounts for both the relationship between present and origin volatilities, as well as the initial scaling factor used for a given cycle, as indicated by Equation~\eqref{eq:relativegap}.

Both methods perform well (AUCs of between 0.70 and 0.98), and Distance to Drift provides the greater AUC in all sixteen cases. Advantages of Distance to Drift are 0.009 to 0.022 at 5 observations and 0.025 to 0.058 at 60 observations. The enhanced performance is consistent with a greater importance of volatility information for longer horizons. Forecasts from cycles initialised at different origins are combined for this analysis, so both differences in relative volatilities and differences in the estimated initial scaling factors contribute to the difference in AUC.

Significant (5\%) improvements in AUC are observed in four cases, three relating to different indicator horizons. The evidence is therefore strongest for ranking the market indicators. Moreover, the consistently favourable differences suggest that our approach provides a broader, though not always significant, benefit in ordering series. Together with the probability analysis, the results show that a ranking can be useful even when the probability attached to it needs recalibration.

\section{Conclusion}\label{sec:conc}

This study expresses how far a series is from a review boundary and provides information regarding how likely and when series cross such boundaries, and where most attention should be directed. For four different data sets, the feedback boundary is crossed between 0.85 and 1.19 times as often as targeted, whereas the standard normal boundary is crossed up to three times as often as targeted (2.4 to 3.0 times at $\alpha=0.05$). Further, probability predictions add information regarding likely crossings beyond just the overall probability of crossing. Brier skill is positive in all sixteen sample--horizon combinations and lies between 0.15 and 0.28 for stocks, exchange rates and market indicators. Moreover, a past-based isotonic transformation improves the level of the probabilities in some markets, bringing the ratio of predicted to observed frequency to between 0.92 and 0.99 for stocks and market indicators. Distance to Drift ranks series better than relative proximity in all sixteen comparisons, with gains in AUC that rise from 0.009--0.022 at five days to 0.025--0.058 at sixty days.

Success in one monitoring task need not imply success in another. A boundary can produce the required number of crossings and yet crossings tend to be concentrated in periods of high market stress. Furthermore, low forecast probabilities may understate risk. Forecasts below 0.01 make up 78\% to 85\% of all forecasts but are followed by 19\% to 33\% of all crossings. The one-boundary timing approximation achieves better agreement with its nominal probabilities for stock, exchange rate and market indicator data than for cryptocurrency data. Within the predicted median time, 45\% to 56\% of forecasts are followed by a crossing in the first three samples, against a target of 50\%, compared with 31\% for cryptocurrencies. Separately analysing these aspects allows both prediction of whether and when series cross review boundaries and recognition of areas within a monitoring process which may require further refinement. A monitor can then define suitable review boundaries for a desired review frequency, order series according to their Distance to Drift and send an alert when the probability of crossing within a specified period exceeds a defined level, all from the position of each series and its recent volatility. In our samples, such an alert at a 30-day probability of 0.25 precedes 87\% to 99\% of crossings, with a median warning of 14 to 22 days.

Several extensions would strengthen these conclusions. The equity sample is based on the 2025 composition of the S\&P~100 and on series with complete histories, and a point-in-time sample would extend the evidence to firms that entered or left the index. The comparison could also be widened to crossing forecasts from GARCH models and historical simulation, evaluated on the same events. The intervals are based on one bootstrap block length, and the timing analysis covers horizons within the remaining observation window, so other block lengths and longer horizons are natural extensions. Finally, the target probabilities and the alert threshold are chosen for illustration, and linking them to the costs of reviews and of missed crossings would turn the framework into an explicit decision rule for allocating review effort.

\section*{Authorship contribution statement}
\textbf{Abdullah Karasan:} Conceptualization, Methodology, Software, Formal analysis, Data curation, Writing original draft. \textbf{Gerhard-Wilhelm Weber:} Writing, review \& editing, Supervision.

\section*{Declaration of competing interest}
The authors declare that they have no known competing financial interests or personal relationships that could have appeared to influence the work reported in this paper.

\section*{Data availability}
Equity data are from CRSP and are available through Wharton Research Data Services under licence. Exchange rates and market indicators are publicly available from FRED, and cryptocurrency prices from Yahoo Finance. The code is available here\footnote{https://github.com/abdullahkarasan/distance-to-drift}.

\section*{Declaration of generative AI and AI-assisted technologies in the writing process}
During the preparation of this work the authors used Claude for coding. After using this tool, the authors reviewed and edited the codes as needed and take full responsibility for it.

\appendix
\section{Two-sided Brownian exit calculations}\label{app:exit}

For continuous monitoring, let $u(y,h)$ be the probability of remaining in $(-L,L)$ for the next $h$ periods, starting from $y\in(-L,L)$. The killed Brownian transition problem gives the heat equation $\partial_hu=(\sigma^2/2)\partial_{yy}u$, with $u(\pm L,h)=0$ and $u(y,0)=1$. Expanding the initial constant in the cosine eigenfunctions yields, for $h>0$,
\begin{equation}\label{eq:exactexit}
\Pr(\tau_{\mathrm{cont}}\le h\mid Y_t=y)
=1-\frac{4}{\pi}\sum_{k=0}^{\infty}
\frac{(-1)^k}{2k+1}
\cos\!\left(\frac{(2k+1)\pi y}{2L}\right)
\exp\!\left(-\frac{(2k+1)^2\pi^2\sigma^2h}{8L^2}\right).
\end{equation}
This formula retains the interaction between the two boundaries. It is an analytical reference for the Gaussian model, not a replacement calculation underlying the empirical tables in this manuscript.

For the order-statistic boundary in \eqref{eq:rankcoverage}, the absence of ties and exchangeability make the rank of the new value uniform on $1,\ldots,n+1$. Exceeding the $j$th calibration order statistic is equivalent to that rank being greater than $j$, which gives $(n+1-j)/(n+1)$. Writing $j=n(1-\alpha)+r$ with $0\le r<1$ shows that the deviation from $\alpha$ equals $(1-\alpha-r)/(n+1)$ and has absolute value at most $1/(n+1)$. This argument does not assert exchangeability of the rolling financial observations.


\begin{thebibliography}{26}
\expandafter\ifx\csname natexlab\endcsname\relax\def\natexlab#1{#1}\fi

\bibitem[{Bakshi and Panayotov(2010)}]{BakshiPanayotov2010}
Bakshi, G., Panayotov, G., 2010. First-passage probability, jump models, and intra-horizon risk. Journal of Financial Economics 95, 20--40.

\bibitem[{Barber et~al.(2023)}]{BarberEtAl2023}
Barber, R.F., Cand\`es, E.J., Ramdas, A., Tibshirani, R.J., 2023. Conformal prediction beyond exchangeability. Annals of Statistics 51, 816--845.

\bibitem[{Barone-Adesi et~al.(1999)}]{BaroneAdesiEtAl1999}
Barone-Adesi, G., Giannopoulos, K., Vosper, L., 1999. VaR without correlations for portfolios of derivative securities. Journal of Futures Markets 19, 583--602.

\bibitem[{Bharath and Shumway(2008)}]{BharathShumway2008}
Bharath, S.T., Shumway, T., 2008. Forecasting default with the Merton distance to default model. Review of Financial Studies 21, 1339--1369.

\bibitem[{Black and Cox(1976)}]{BlackCox1976}
Black, F., Cox, J.C., 1976. Valuing corporate securities: Some effects of bond indenture provisions. Journal of Finance 31, 351--367.

\bibitem[{Bollerslev(1986)}]{Bollerslev1986}
Bollerslev, T., 1986. Generalized autoregressive conditional heteroskedasticity. Journal of Econometrics 31, 307--327.

\bibitem[{Boudoukh et~al.(2004)}]{BoudoukhEtAl2004}
Boudoukh, J., Richardson, M., Stanton, R., Whitelaw, R.F., 2004. MaxVaR: Long-horizon value at risk in a mark-to-market environment. Journal of Investment Management 2 (3).

\bibitem[{Broadie et~al.(1997)}]{BroadieGlassermanKou1997}
Broadie, M., Glasserman, P., Kou, S., 1997. A continuity correction for discrete barrier options. Mathematical Finance 7, 325--349.

\bibitem[{Christoffersen(1998)}]{Christoffersen1998}
Christoffersen, P.F., 1998. Evaluating interval forecasts. International Economic Review 39, 841--862.

\bibitem[{Crosbie and Bohn(2003)}]{CrosbieBohn2003}
Crosbie, P., Bohn, J., 2003. Modeling Default Risk. Moody's KMV, San Francisco.

\bibitem[{Gibbs and Cand\`es(2021)}]{GibbsCandes2021}
Gibbs, I., Cand\`es, E., 2021. Adaptive conformal inference under distribution shift. Advances in Neural Information Processing Systems 34, 1660--1672.

\bibitem[{Gneiting and Raftery(2007)}]{GneitingRaftery2007}
Gneiting, T., Raftery, A.E., 2007. Strictly proper scoring rules, prediction, and estimation. Journal of the American Statistical Association 102, 359--378.

\bibitem[{Hanley and McNeil(1982)}]{HanleyMcNeil1982}
Hanley, J.A., McNeil, B.J., 1982. The meaning and use of the area under a receiver operating characteristic (ROC) curve. Radiology 143, 29--36.

\bibitem[{Hansen and Lunde(2005)}]{HansenLunde2005}
Hansen, P.R., Lunde, A., 2005. A forecast comparison of volatility models: Does anything beat a GARCH(1,1)? Journal of Applied Econometrics 20, 873--889.

\bibitem[{Karatzas and Shreve(1991)}]{KaratzasShreve1991}
Karatzas, I., Shreve, S.E., 1991. Brownian Motion and Stochastic Calculus. 2nd ed., Springer, New York.

\bibitem[{Kritzman and Rich(2002)}]{KritzmanRich2002}
Kritzman, M., Rich, D., 2002. The mismeasurement of risk. Financial Analysts Journal 58, 91--99.

\bibitem[{K\"ur\"um et~al.(2012)}]{KurumYildirakWeber2012}
K\"ur\"um, E., Yildirak, K., Weber, G.-W., 2012. A classification problem of credit risk rating investigated and solved by optimisation of the ROC curve. Central European Journal of Operations Research 20, 529--557.

\bibitem[{Lessmann et~al.(2015)}]{LessmannEtAl2015}
Lessmann, S., Baesens, B., Seow, H.-V., Thomas, L.C., 2015. Benchmarking state-of-the-art classification algorithms for credit scoring: An update of research. European Journal of Operational Research 247, 124--136.

\bibitem[{Lo and MacKinlay(1988)}]{LoMacKinlay1988}
Lo, A.W., MacKinlay, A.C., 1988. Stock market prices do not follow random walks: Evidence from a simple specification test. Review of Financial Studies 1, 41--66.

\bibitem[{Merton(1974)}]{Merton1974}
Merton, R.C., 1974. On the pricing of corporate debt: The risk structure of interest rates. Journal of Finance 29, 449--470.

\bibitem[{Roberts(1959)}]{Roberts1959}
Roberts, S.W., 1959. Control chart tests based on geometric moving averages. Technometrics 1, 239--250.

\bibitem[{Si et~al.(2011)}]{SiEtAl2011}
Si, X.-S., Wang, W., Hu, C.-H., Zhou, D.-H., 2011. Remaining useful life estimation -- A review on the statistical data driven approaches. European Journal of Operational Research 213, 1--14.

\bibitem[{Vovk et~al.(2005)}]{VovkGammermanShafer2005}
Vovk, V., Gammerman, A., Shafer, G., 2005. Algorithmic Learning in a Random World. Springer, New York.

\bibitem[{Xu and Xie(2023)}]{XuXie2023}
Xu, C., Xie, Y., 2023. Sequential predictive conformal inference for time series. Proceedings of Machine Learning Research 202, 38707--38727.

\bibitem[{Zadrozny and Elkan(2002)}]{ZadroznyElkan2002}
Zadrozny, B., Elkan, C., 2002. Transforming classifier scores into accurate multiclass probability estimates, in: Proceedings of the Eighth ACM SIGKDD International Conference on Knowledge Discovery and Data Mining, pp. 694--699.

\bibitem[{Zhang et~al.(2018)}]{ZhangEtAl2018}
Zhang, Z., Si, X., Hu, C., Lei, Y., 2018. Degradation data analysis and remaining useful life estimation: A review on Wiener-process-based methods. European Journal of Operational Research 271, 775--796.

\end{thebibliography}
\end{document}